\documentclass[sigconf,nonacm]{acmart}
\usepackage{xspace}
\usepackage{array}
\usepackage{tikz}
\usepackage{fontawesome5}
\usetikzlibrary{arrows.meta,positioning,backgrounds,shadows}

\definecolor{sokInk}{HTML}{26344A}
\definecolor{sokWarm}{HTML}{FBEAE2}
\definecolor{sokWarmLine}{HTML}{A94A2E}
\definecolor{sokBlue}{HTML}{E8EFFB}
\definecolor{sokBlueLine}{HTML}{496AAB}
\definecolor{sokSand}{HTML}{F8F0DC}
\definecolor{sokSandLine}{HTML}{8B641D}
\definecolor{sokBlueTwo}{HTML}{E0EFF4}
\definecolor{sokBlueTwoLine}{HTML}{2D7690}

\newcommand{\sokbadge}[3]{%
  \begin{scope}[shift={(#1,#2)}]
    \fill[white] (0,0) circle (19);
    \fill[ic] (0,0) circle (16.5);
    \draw[ic!60!black,line width=0.4pt] (0,0) circle (16.5);
    #3
  \end{scope}}
\tikzset{
  sok/person/.pic={
    \path[fill=pc,draw=pc!70!black] (-14,0) -- (-14,13)
      .. controls (-14,24) and (14,24) .. (14,13) -- (14,0) -- cycle;
    \path[fill=pc,draw=pc!70!black] (0,34) circle (11);
  },
  sok/card/.pic={
    \path[fill=ic!62!black,draw=ic!62!black,rounded corners=3pt] (5,-5) rectangle (55,61);
    \path[fill=ic,draw=ic!62!black,rounded corners=3pt] (0,0) rectangle (50,66);
    \path[fill=white,rounded corners=1.5pt] (4,4) rectangle (46,62);
    \begin{scope}[shift={(25,10)},scale=0.95]\colorlet{pc}{ic}\pic{sok/person};\end{scope}
  },
  sok/cardlines/.pic={
    \path[fill=ic!62!black,draw=ic!62!black,rounded corners=3pt] (5,-5) rectangle (55,61);
    \path[fill=ic,draw=ic!62!black,rounded corners=3pt] (0,0) rectangle (50,66);
    \path[fill=white,rounded corners=1.5pt] (4,4) rectangle (46,62);
    \begin{scope}[shift={(25,31)},scale=0.62]\colorlet{pc}{ic}\pic{sok/person};\end{scope}
    \draw[ic,line width=0.5pt] (12,23)--(38,23) (12,14)--(30,14);
  },
  sok/l0/.pic={
    \colorlet{ic}{sokWarmLine}
    \begin{scope}[shift={(0,6)}]
    \path[fill=ic!58!black,draw=ic!58!black,rounded corners=4pt] (14,14) rectangle (97,70);
    \path[fill=ic,draw=ic!58!black,rounded corners=4pt] (5,20) rectangle (89,76);
    \draw[white!70!ic,line width=0.8pt] (13,72)--(48,72);
    \fill[white] (31,48) circle (19);
    \fill[sokInk] (31,48) circle (15);
    \draw[sokInk!40,line width=0.7pt] (31,48) circle (9);
    \fill[white!75!sokInk] (27,53) circle (3.5);
    \path[fill=sokInk,rounded corners=2pt] (57,34) rectangle (83,62);
    \draw[white,line width=0.45pt] (61,48) .. controls (67,57) and (77,57) .. (79,48)
      .. controls (77,39) and (67,39) .. (61,48);
    \fill[white] (70,48) circle (3);
    \end{scope}
  },
  sok/l1/.pic={
    \colorlet{ic}{sokBlueLine}
    \begin{scope}[shift={(4,50)},rotate=9,scale=0.5]\pic{sok/card};\end{scope}
    \begin{scope}[shift={(60,34)},rotate=-9,scale=0.5]\pic{sok/card};\end{scope}
    \fill[white,opacity=0.9] (45,52) circle (27);
    \begin{scope}[shift={(45,35)},scale=0.62]\colorlet{pc}{ic}\pic{sok/person};\end{scope}
    \draw[ic,line width=1.3pt] (45,52) circle (27);
    \draw[ic!62!black,line width=1.9pt,line cap=round] (65,32)--(88,9);
  },
  sok/l2/.pic={
    \colorlet{ic}{sokBlueTwoLine}
    \foreach \k/\p in {4/72,3/64,2/56,1/48}{
      \path[fill=ic!\p!white,draw=ic!62!black,rounded corners=3pt]
        (6+\k*5,4+\k*2.5) rectangle (50+\k*5,70+\k*2.5);
    }
    \begin{scope}[shift={(6,4)},scale=0.88]\pic{sok/card};\end{scope}
    \sokbadge{78}{78}{%
      \draw[white,line width=0.55pt,->,>={Latex[length=1.6pt]}]
        (150:8) arc[start angle=150,end angle=-20,radius=8];
      \draw[white,line width=0.55pt,->,>={Latex[length=1.6pt]}]
        (330:8) arc[start angle=330,end angle=160,radius=8];}
  },
  sok/l3/.pic={
    \colorlet{ic}{sokSandLine}
    \path[fill=ic!62!black,draw=ic!62!black,rounded corners=3pt] (7,43) rectangle (67,83);
    \path[fill=ic,draw=ic!62!black,rounded corners=3pt] (2,48) rectangle (62,88);
    \path[fill=white,rounded corners=1.5pt] (6,52) rectangle (58,84);
    \begin{scope}[shift={(20,55)},scale=0.5]\colorlet{pc}{ic}\pic{sok/person};\end{scope}
    \draw[ic,line width=0.5pt] (38,76)--(52,76) (38,68)--(52,68) (38,60)--(47,60);
    \path[fill=ic!62!black,draw=ic!62!black,rounded corners=3pt] (63,3) rectangle (91,52);
    \path[fill=ic,draw=ic!62!black,rounded corners=3pt] (58,8) rectangle (86,57);
    \path[fill=white,rounded corners=1.5pt] (61,12) rectangle (83,53);
    \begin{scope}[shift={(72,18)},scale=0.5]\colorlet{pc}{ic}\pic{sok/person};\end{scope}
    \sokbadge{34}{40}{%
      \draw[white,line width=0.7pt] (-4.2,0) circle (6);
      \draw[white,line width=0.7pt] (4.2,0) circle (6);}
  },
  sok/l4/.pic={
    \colorlet{ic}{sokSandLine}
    \begin{scope}[shift={(60,12)},scale=0.78]\pic{sok/cardlines};\end{scope}
    \begin{scope}[shift={(28,6)},scale=1.25]\colorlet{pc}{ic}\pic{sok/person};\end{scope}
    \sokbadge{48}{28}{%
      \draw[white,line width=0.8pt] (-7,0)--(-2,-5)--(7,6);}
  },
  sok/l5/.pic={
    \colorlet{ic}{sokSandLine}
    \begin{scope}[shift={(8,10)},scale=1.05]\pic{sok/cardlines};\end{scope}
    \sokbadge{78}{78}{%
      \draw[white,line width=0.6pt] (0,0) circle (9);
      \draw[white,line width=0.6pt] (0,6)--(0,0)--(4,-3);}
  },
  sok/q0/.pic={
    \colorlet{ic}{sokBlueLine}
    \begin{scope}[shift={(8,8)},scale=1.1]\pic{sok/card};\end{scope}
    \sokbadge{80}{80}{%
      \draw[white,line width=0.65pt] (0,0) circle (8);
      \draw[white,line width=0.65pt] (-5.7,5.7)--(5.7,-5.7);}
  },
  sok/q1/.pic={
    \colorlet{ic}{sokBlueTwoLine}
    \begin{scope}[shift={(4,22)},scale=0.92]\pic{sok/card};\end{scope}
    \path[fill=ic!62!black,draw=ic!62!black,rounded corners=2pt] (52,8) rectangle (96,22);
    \path[fill=ic,draw=ic!62!black,rounded corners=2pt] (50,12) rectangle (92,24);
    \path[fill=ic,draw=ic!62!black] (62,24)--(80,24)--(76,44)--(66,44)--cycle;
    \path[fill=ic!70!white,draw=ic!62!black] (71,56) circle (12);
  },
  sok/q2/.pic={
    \colorlet{ic}{sokBlueTwoLine}
    \foreach \y in {2,26,50}{
      \path[fill=ic!62!black,draw=ic!62!black] (62,\y-8)--(92,\y+4)--(92,\y+16)--(62,\y+4)--cycle;
      \path[fill=ic!55!white,draw=ic!62!black] (8,\y+12)--(62,\y+4)--(92,\y+16)--(38,\y+24)--cycle;
      \path[fill=ic,draw=ic!62!black,rounded corners=0.5pt]
        (8,\y-3)--(62,\y-8)--(62,\y+4)--(8,\y+12)--cycle;
      \fill[white] (18,\y+3) circle (2.4);
    }
    \sokbadge{76}{82}{%
      \draw[white,line width=0.6pt,<->,>={Latex[length=1.8pt]}] (0,-9)--(0,9);}
  },
}
\newcommand{\SokIcon}[2]{%
  \resizebox{!}{#2}{%
    \begin{tikzpicture}[x=0.1mm,y=0.1mm,line width=0.4pt,line join=round,line cap=round,
      every pic/.style={transform shape}]
      \path[use as bounding box] (0,0) rectangle (100,100);
      \pic{sok/#1};
    \end{tikzpicture}%
  }%
}

\newcommand{\blue}[1]{#1}                                  
\newcommand{\mc}[1]{\ifstrequal{#1}{P}{\colorbox{sokBlue!70}{\strut\textsf{P}}}{\ifstrequal{#1}{C}{\colorbox{sokBlueTwo!75}{\strut\textsf{C}}}{\ifstrequal{#1}{H}{\colorbox{sokSand!90}{\strut\textsf{H}}}{\ifstrequal{#1}{O}{\colorbox{sokWarm!95}{\strut\textsf{O}}}{\ifstrequal{#1}{U}{\colorbox{black!8}{\strut\textsf{U}}}{\textsf{--}}}}}}}
\newcommand{\linkref}[1]{\textsf{#1}}            
\newcommand{\gP}{\textsf{P}\xspace}
\newcommand{\gC}{\textsf{C}\xspace}
\newcommand{\gH}{\textsf{H}\xspace}
\newcommand{\gO}{\textsf{O}\xspace}
\newcommand{\gU}{\textsf{U}\xspace}

\setcopyright{none}
\begin{document}

\title[SoK: Who Guarantees Uniqueness?]{SoK: Who Guarantees Uniqueness? Provenance and Trust Placement in Biometric Deduplication}

\author{Zibin Lin}
\affiliation{%
  \institution{Shenzhen University}
  \city{Shenzhen}
  \country{China}}

\author{Taotao Wang}
\authornote{Corresponding author: ttwang@szu.edu.cn.}
\affiliation{%
  \institution{Shenzhen University}
  \city{Shenzhen}
  \country{China}}

\author{Shengli Zhang}
\affiliation{%
  \institution{Shenzhen University}
  \city{Shenzhen}
  \country{China}}

\author{Xiaoxiao Wu}
\affiliation{%
  \institution{Shenzhen University}
  \city{Shenzhen}
  \country{China}}

\author{Soung Chang Liew}
\affiliation{%
  \institution{The Chinese University of Hong Kong}
  \city{Hong Kong}
  \country{China}}

\renewcommand{\shortauthors}{Lin et al.}

\begin{abstract}
Biometric identity systems compare new enrolments against \blue{existing records to
support the claim that each person holds at most one credential or entitlement. This
process, called deduplication, depends on both the matching method and the set
of people represented in the database being searched, or gallery. Evaluating the
resulting uniqueness claim also requires knowing how biometric inputs are
captured and how credentials are subsequently accepted. We identify six
requirements, which we call obligations, from enrolment capture to credential
acceptance. For each applicable obligation with sufficient public evidence,
we determine whether correctness is publicly verifiable or depends on a
committee, attested hardware, or an operator, which we call its guarantor type.
We examine 23 documented systems and mechanisms: eight biometric
deduplication systems and 15 related designs included for comparison.
Even systems that rely on the same types of guarantor for query correctness
and gallery maintenance can differ in who supplies the records for a query,
who authorizes updates, and who carries them out.} Public
verification can show that a directory preserves its committed history as
new entries are added, without establishing that those additions were
authorized. Whether verification covers authorization depends on the
evidence included in the check. At credential use, the actual
acceptance conditions determine whether a fresh biometric check is required
and which status changes are enforced. We use these distinctions to compare
design choices by the obligations they cover, the trust they retain, and
the information they reveal. The resulting guidance helps designers and
relying parties specify a uniqueness claim and identify the evidence needed
to support it across system interfaces.
\end{abstract}


\maketitle

\section{Introduction}\label{sec:intro}

\blue{A service that accepts a proof-of-personhood credential relies on a claim
about an individual whose identity it may not have independently established:
that the credential represents a distinct person. This claim supports limits of
one account, identity, or benefit per person.} Biometric deduplication compares a new enrolment
against a database of earlier enrolment records, called a gallery, and permits
issuance when no close match is found. Personhood services, foundational identity platforms, and
humanitarian registration use this \blue{approach}~\cite{worldwhitepaper,
cag2021aadhaar,edalatnejad2023janus}. Because biometric material is persistent,
privacy-preserving designs protect the gallery \blue{using} encryption, secret
sharing, or \blue{a trusted execution platform. A relying party, the organization that
verifies or accepts the credential, may therefore receive only a compact result,
while the set of records searched and its history remain hidden.}

A correct \blue{query} result depends on which \blue{records are} searched. If a required
enrolment record is missing from the gallery, a later query for the same
person can return no match even when the matcher \blue{operates} correctly. \blue{Query
correctness alone therefore does not establish that all required enrolments were
added to the gallery. Similarly, an authentic credential is not necessarily bound
to the biometric input that passed the comparison unless the issuance process
verifies this connection. Performing the deduplication query correctly, recording
all required enrolments, and binding the issued credential to the checked input
are thus distinct requirements, which we call obligations, that support a
uniqueness claim. Responsibility for
fulfilling these obligations may rest with different operators, committees,
devices, or public verifiers. Assessing the complete claim therefore requires a
framework that identifies what each mechanism verifies and who guarantees the
facts beyond its scope. How are responsibilities for the deduplication query and
gallery maintenance divided? Which authorization facts can an external verifier
check? Which biometric and status checks does a relying party require before
accepting a credential?}

We compare documented versions and workflows of 23 systems and mechanisms:
eight biometric deduplication systems and \blue{15} related designs and
mechanisms. We \blue{divide} the path from enrolment capture to credential
acceptance into six obligations. \blue{For each applicable obligation, we identify its
guarantor, the actor or mechanism on which its correctness depends, and classify
the guarantor type: public verification, a committee, attested hardware, or an
operator. Available public evidence allows us
to classify both deduplication-query correctness and} gallery maintenance in six
of the eight biometric systems.
In three of these six systems, the two obligations \blue{depend on different
types of guarantors}: for example, World ID~\cite{bloemen2024ampc,worldirisfixed} and
Janus~\cite{edalatnejad2023janus} use committees \blue{for query correctness but
operators for gallery maintenance}. In the other three systems, both
obligations \blue{depend on the same type of guarantor}: Aadhaar~\cite{cag2021aadhaar} and
MOSIP~\cite{mosipabis2021,mosipregistrationfixed}, for example, rely on
operators for both. \blue{These classifications indicate how correctness is
guaranteed, not the identity of the responsible party. For example, query
correctness and gallery maintenance may both depend on operators while being
entrusted to different operators. A meaningful comparison
must therefore identify separately who guarantees query correctness and who
selects and maintains the gallery records being searched.}

The contributions of this paper are summarized as follows.
\begin{itemize}
  \item \textbf{A common framework for comparing guarantees.}
  \blue{We divide the path from enrolment capture to credential acceptance into
  six obligations. For each obligation, we examine the documented workflow,
  classify whether correctness is publicly verifiable or depends on a committee,
  attested hardware, or an operator, and record the supporting evidence and
  system version. This framework enables structured comparisons among national
  identity systems, protected biometric databases, and proof-of-personhood
  services, while clearly distinguishing related mechanisms included as
  comparison cases.}

  \item \textbf{Findings from cross-system comparisons.}
  \blue{World ID and Janus both rely on a committee for query correctness and
  on operators for gallery maintenance, yet they assign different responsibilities
  for carrying out gallery updates. SEEMless auditors check that key updates
  preserve earlier records, but users check that new keys are the ones they
  chose~\cite{chase2019seemless}; in the zk-creds issuance workflow we examine,
  third parties can check the evidence authorizing
  issuance~\cite{rosenberg2023zkcreds}. Public verification thus covers
  authorization only when its evidence includes it. The
  credential-acceptance workflow determines which biometric and status checks are
  required, as illustrated by World ID, WebAuthn, and SARA. Finally, we use seven
  synthetic cases to illustrate how obligations interact, including cases adapted
  from the BioBind artifact~\cite{wang2026biobind}, which connects biometric
  deduplication with authentication.}

  \item \textbf{Design guidance derived from the comparisons.}
  \blue{We identify the information a system should report to make its uniqueness
  claim assessable. Our guidance links assigned responsibilities, evidence of
  authorization, and credential-acceptance conditions. It also explains how to
  evaluate changes in retained trust and information disclosure when mechanisms
  are replaced or modified.}
\end{itemize}

The remainder of this paper is organized as follows.
Section~\ref{sec:background} introduces the settings and scope, and
Section~\ref{sec:method} describes the systematization methodology.
Section~\ref{sec:links} analyzes the six obligations, and
Section~\ref{sec:findings} presents the cross-system findings.
Sections~\ref{sec:design} and~\ref{sec:open} discuss design guidance and open
problems. Sections~\ref{sec:discussion} and~\ref{sec:related} address
limitations and related work, and Section~\ref{sec:conclusion} concludes.

\section{Background and Scope}\label{sec:background}

\paragraph{Uniqueness as a service.}
\blue{Biometric deduplication helps limit each person to one credential or entitlement within a
defined population. This limit supports} Sybil
resistance in open systems~\cite{douceur2002sybil}, one-person-one-vote
governance~\cite{borge2017pop,ford2020identity}, humanitarian
\blue{aid programmes intended to provide aid once to each recipient}~\cite{edalatnejad2023janus}, and national
identity programmes that issue one number per resident~\cite{cag2021aadhaar}.
Recent proposals for personhood credentials \blue{extend a similar guarantee} to online services
\blue{seeking} to distinguish \blue{individual} people from
automated accounts~\cite{adler2024phc}.

\blue{These systems combine biometric capture, enrolment-time deduplication,
gallery maintenance, and subsequent credential use. During enrolment, a capture
device converts a biometric sample into a feature representation, known as a
template. A one-to-many (1:N) comparison then checks the template against the
enrolment records in a gallery to determine whether the person is already
enrolled. If enrolment succeeds, the system associates the template with an
identifier or credential and adds the relevant record to the gallery. Systems
differ in when this addition occurs relative to the comparison and any required
adjudication. At credential use, some workflows require evidence that the
presenter is the person who enrolled. A one-to-one (1:1) check can
provide such evidence by comparing a newly captured template with the stored
template associated with the credential. The credential may later be suspended,
revoked, or renewed.}

\paragraph{Why privacy makes this hard.}
Biometric traits are long-lived and cannot readily be reissued, so a gallery of
\blue{biometric} templates is a high-value target. Some privacy-preserving deduplication designs
\blue{conceal} the gallery from individual operators \blue{by distributing it across
non-colluding servers using secret sharing}~\cite{bloemen2024ampc,edalatnejad2023janus}, by
\blue{encrypting it with homomorphic encryption}~\cite{xin2026biozkfhe}, or by
confining it to trusted hardware~\cite{edalatnejad2023janus}. \blue{Although these
approaches protect biometric templates, they also limit the evidence available to
external auditors. An auditor who cannot inspect individual records needs
alternative evidence to determine whether required records were included,
unauthorized records were excluded, and changes to the gallery were properly
authorized. Our design-space analysis examines which obligations can be verified
while preserving gallery privacy and what information each form of verification
reveals.}

\paragraph{Three application settings.}
\blue{We consider three application settings in which biometric deduplication
supports a claim that each person is enrolled no more than once. These settings
differ in the population covered, the organization responsible for enrolment, and
the parties that use the resulting identity or credential:}
\begin{itemize}
  \item \textbf{Biometric proof of personhood (PoP).} An organisation operates
  dedicated \blue{biometric-capture} hardware and issues credentials that third-party services
  accept as evidence \blue{that the holder represents a unique person} (e.g., World ID~\cite{worldwhitepaper}).
  \item \textbf{National and foundational ID.} A government agency enrols
  residents, \blue{compares new enrolments against a national biometric gallery to
  detect duplicates}, and \blue{provides authentication services to public- and
  private-sector organizations} (e.g.,
  Aadhaar~\cite{cag2021aadhaar}). We analyze MOSIP as a reference platform
  and the EU shared biometric matching service as \blue{related} border-identity
  infrastructure, without inferring an adopter's configuration from either.
  \item \textbf{Humanitarian registration.} An aid organisation registers
  recipients in the field and must prevent double registration while protecting
  a vulnerable population~\cite{edalatnejad2023janus}. \blue{We treat token-based
  aid-distribution systems such as NYADID~\cite{wang2023nyadid} as related
  controls, rather than as implementations of biometric 1:N
  deduplication during registration.}
\end{itemize}
\blue{In addition to deployed biometric systems, we examine academic constructions
designed to support similar uniqueness claims. We also consider systems that
address related problems, such as verifiable key
directories~\cite{chase2019seemless}, to assess how their mechanisms could support
particular obligations in biometric deduplication.}

\paragraph{Scope.}
\blue{We systematize how each obligation along the path from biometric capture to
credential acceptance is guaranteed in systems designed for biometric 1:N
deduplication.} Protection of the gallery (plaintext, secure multiparty
computation (MPC), secret sharing, homomorphic encryption, enclave) and degree of decentralization are
comparison \blue{dimensions rather than} inclusion criteria. Systems that only authenticate
(1:1) or that enforce uniqueness without biometrics are kept as controls. We do not evaluate recognition accuracy, presentation-attack
detection, or the physical security of sensors; we record whether a system
addresses liveness but do not code it. We do not evaluate legal frameworks
themselves. We use regulations as evidence only when they directly specify
a system's operational rules, such as who may authorize changes to identity
records. Our
analysis is limited to publicly documented designs and open-source code (Section~\ref{sec:method}).

\section{Systematization Methodology}\label{sec:method}

Our method separates an identity claim into six obligations and identifies
the actor or mechanism on which each obligation's correctness depends. We
call that actor or mechanism its \emph{guarantor}. Each assignment records
supporting evidence and fixes the system, version, workflow variant, and
checking goal; together, these define the \emph{analysis unit}. A workflow
may have several paths, such as biometric authentication and a PIN fallback;
we record which paths are enabled in the variant analysed. We use
\emph{subguarantee} for a check that establishes only part of an obligation.

\subsection{The Six Obligations}\label{sec:method:chain}

\begin{figure*}[!t]
  \centering
  \begin{tikzpicture}[
    x=1cm, y=1cm,
    card/.style={draw=black!12, rounded corners=7pt, fill=white,
      minimum width=2.4cm, minimum height=2.76cm, inner sep=0pt},
    keycard/.style={card, draw=sokBlueLine!85, line width=0.6pt,
      fill=sokBlueLine!5},
    tag/.style={rounded corners=4.6pt, inner xsep=4.5pt, inner ysep=1.6pt,
      font=\bfseries\scriptsize, text=white},
    nohyph/.style={execute at begin node={\hyphenpenalty=10000\exhyphenpenalty=10000}},
    title/.style={font=\bfseries\footnotesize, text=sokInk, align=center,
      text width=2.3cm, anchor=center, inner sep=0pt, nohyph},
    question/.style={font=\scriptsize, text=sokInk!85, align=center,
      text width=2.2cm, anchor=north, inner sep=0pt, nohyph},
    phase/.style={font=\bfseries\small, anchor=west,
      text height=1.6ex, text depth=0.3ex},
    num/.style={circle, text=white, font=\bfseries\scriptsize, inner sep=1.8pt},
    flow/.style={-{Latex[round, length=2mm]}, draw=sokInk!90, line width=0.65pt},
    return/.style={-{Latex[round, length=1.8mm]}, draw=sokBlueLine,
      dash pattern=on 2.2pt off 1.6pt, line width=0.65pt, rounded corners=3pt}
  ]
    \def\cy{-0.3}
    \begin{scope}[on background layer]
      \draw[draw=sokWarmLine!30,fill=sokWarm,rounded corners=10pt]
        (-1.38,-2.42) rectangle (1.38,1.95);
      \draw[draw=sokBlueLine!30,fill=sokBlue,rounded corners=10pt]
        (1.52,-2.42) rectangle (7.18,1.95);
      \draw[draw=sokSandLine!30,fill=sokSand,rounded corners=10pt]
        (7.32,-2.42) rectangle (15.88,1.95);
      \foreach \x/\o in {0.0/0, 2.9/0, 5.8/0.16, 8.7/0, 11.6/0, 14.5/0}
        \foreach \k in {0.4,0.8,1.2,1.6,2.0}
          \fill[black, opacity=0.022, rounded corners=7pt+\k pt]
            ([xshift=-\k pt, yshift=-1.3pt-\k pt]\x-1.2+\o,\cy-1.38-\o)
            rectangle ([xshift=\k pt, yshift=-1.3pt+\k pt]\x+1.2+\o,\cy+1.38-\o);
      \draw[draw=sokBlueTwoLine!40, fill=sokBlueTwoLine!3, rounded corners=7pt]
        (5.8-1.2+0.16,\cy-1.38-0.16) rectangle (5.8+1.2+0.16,\cy+1.38-0.16);
      \draw[draw=sokBlueTwoLine!60, fill=sokBlueTwoLine!4, rounded corners=7pt]
        (5.8-1.2+0.08,\cy-1.38-0.08) rectangle (5.8+1.2+0.08,\cy+1.38-0.08);
    \end{scope}
    \node[num,fill=sokWarmLine] at (-1.08,1.62) {1};
    \node[phase,text=sokWarmLine] at (-0.86,1.62) {Capture};
    \node[num,fill=sokBlueLine] at (1.82,1.62) {2};
    \node[phase,text=sokBlueLine] at (2.04,1.62) {Establish uniqueness};
    \node[num,fill=sokSandLine] at (7.62,1.62) {3};
    \node[phase,text=sokSandLine] at (7.84,1.62) {Issue and use};
    \node[card]    (l0) at (0.0,\cy)  {};
    \node[keycard] (l1) at (2.9,\cy)  {};
    \node[keycard, draw=sokBlueTwoLine!85, fill=sokBlueTwoLine!5] (l2) at (5.8,\cy)  {};
    \node[card]    (l3) at (8.7,\cy)  {};
    \node[card]    (l4) at (11.6,\cy) {};
    \node[card]    (l5) at (14.5,\cy) {};
    \foreach \x/\c/\ic/\ih/\l/\t/\q in {
      0.0/sokWarmLine/l0/0.79/L0/Enrolment capture/{Template from the claimed capture path?},
      2.9/sokBlueLine/l1/0.74/L1/Deduplication query/{Is the 1:N ``no close match'' correct?},
      5.8/sokBlueTwoLine/l2/0.9/L2/Gallery maintenance/{Are eligible enrolments recorded and changes authorized?},
      8.7/sokSandLine/l3/0.68/L3/Issuance binding/{Is the credential bound to the deduplicated capture?},
      11.6/sokSandLine/l4/0.75/L4/Re-authentication/{Is the 1:1 user the enrolled person?},
      14.5/sokSandLine/l5/0.8/L5/Credential lifecycle/{Is the status valid at acceptance?}} {
      \node[inner sep=0pt] at (\x,\cy+0.80)
        {\SokIcon{\ic}{0.98cm}};
      \node[tag,fill=\c] at (\x-0.78,\cy+1.38) {\linkref{\l}};
      \node[title] at (\x,\cy+0.06) {\t};
      \draw[black!14, line width=0.4pt] (\x-0.95,\cy-0.30) -- (\x+0.95,\cy-0.30);
      \node[question] at (\x,\cy-0.41) {\q};
    }
    \draw[flow] (l0.east) -- (l1.west);
    \draw[flow] (l1.east) -- (l2.west);
    \draw[flow] ([xshift=0.16cm]l2.east) -- (l3.west);
    \draw[flow] (l3.east) -- (l4.west);
    \draw[flow] (l4.east) -- (l5.west);
    \draw[return] ([yshift=-0.16cm]l2.south) -- ++(0,-0.18) -| (l1.south);
    \node[font=\scriptsize\itshape,text=sokBlueLine,inner sep=0pt]
      at (4.35,-2.21) {updated gallery is the input to every later query};
  \end{tikzpicture}
  \caption{Six obligations on the path from capture to an accepted credential.
  Solid arrows trace the dependencies of an enrolment and its credential,
  not a required execution order. The dashed arrow shows how an \linkref{L2}
  update feeds later \linkref{L1} queries. Outlines distinguish the query
  obligation from gallery maintenance; the stacked card represents accumulated
  gallery history.}
  \Description{A horizontal chain of six cards from enrolment capture (L0)
  through deduplication query (L1), gallery maintenance (L2), issuance
  binding (L3), re-authentication (L4), and credential lifecycle (L5). Solid arrows
  connect consecutive cards. A dashed arrow returns from L2 to L1 because an
  updated gallery is the input to every later query. The cards sit in three
  labeled, lightly shaded phase panels; L1 has a blue and L2 a teal outline, each with a
  light tint of that colour, and L2 is drawn as a stack of cards. Each card has an icon, an obligation label, the
  obligation name, and its defining question.}
  \label{fig:identity-chain}
\end{figure*}
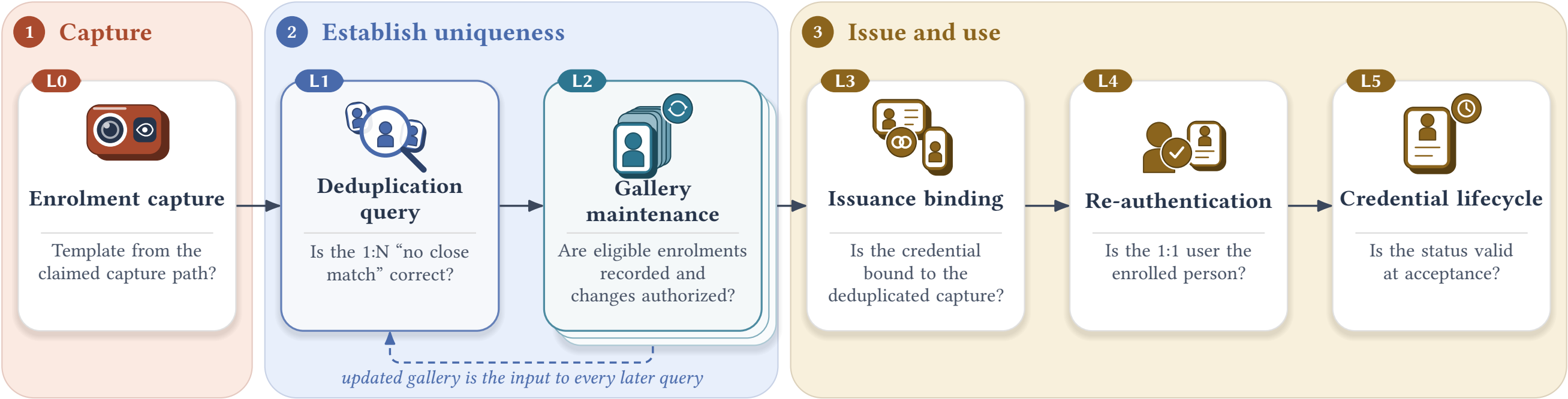

\begin{table*}[!t]
  \caption{Six obligations in a biometric identity chain. Applicability depends
  on the claim and accepted workflow; the rows do not prescribe an execution
  order. Failure examples concern claims that require the corresponding
  obligation. Liveness is not coded.}
  \label{tab:links}
  \small
  \begin{tabular}{llp{0.42\textwidth}p{0.3\textwidth}}
    \toprule
    ID & Name & Question & Failure if missing \\
    \midrule
    \linkref{L0} & Enrolment capture & Does the enrolled template come from the claimed capture path under the specified model? & Unattributed or synthetic enrolments \\
    \linkref{L1} & Deduplication query & Is the 1:N ``no close match'' result computed correctly? & Double enrolment \\
    \linkref{L2} & Gallery maintenance & Are eligible enrolments recorded, and is every change to the gallery (insertion, deletion, migration) authorized and correct? & Omitted, forged, or silently altered entries \\
    \linkref{L3} & Issuance binding & Does the credential bind to the same capture that passed deduplication? & Substitution; resale of eligibility \\
    \linkref{L4} & Re-authentication & Is the person using the credential the enrolled person? & Credential sharing or theft \\
    \linkref{L5} & Credential lifecycle & Do revocation, expiry, and recovery hold at the moment of acceptance? & Acceptance of revoked credentials \\
    \bottomrule
  \end{tabular}
\end{table*}

Figure~\ref{fig:identity-chain} shows how an enrolment feeds later uses and
how a gallery update becomes the input to subsequent queries.
Table~\ref{tab:links} lists the six obligations, labelled \linkref{L0}--\linkref{L5},
and their defining questions. Their applicability depends on the claim and
the accepted workflow; their numbering does not prescribe an execution order.

We code \linkref{L1} and \linkref{L2} separately because they concern
different objects: \linkref{L1} concerns a query over the records supplied to
it, and \linkref{L2} concerns the population those records should represent.
The \linkref{L1} guarantor is the actor or mechanism on which the correctness
of the comparison depends; the \linkref{L2} guarantor is the one on which
admission and later changes depend. This separation lets us compare their
responsibilities even when both obligations have the same guarantor type.

We code \linkref{L0} on the enrolment capture only. Capture at authentication
time is part of \linkref{L4}, because the question there is whether the person
presenting a credential is the enrolled person. For \linkref{L4} we code the
biometric path; non-biometric fallbacks (e.g., one-time passwords or key-only
use) are recorded as notes and affect the coded guarantor when they reach the
same acceptance interface in the fixed configuration. \linkref{L5} concerns credentials; removal of
gallery entries belongs to \linkref{L2}.

\paragraph{Claim and composition semantics.}
Let $G_t$ denote the gallery snapshot selected for an enrolment decision at
time $t$: the records supplied for that query. The population is the set of
people those records are intended to represent.
A query guarantee establishes a statement of the form
$Q(x,G_t,\theta)=\mathsf{nomatch}$, where $Q$ is the result of the 1:N
comparison of a supplied biometric query input (probe) $x$ with $G_t$ under
comparison policy $\theta$. A one-person-one-entitlement claim needs more: $x$ must
represent the claimed capture, $G_t$ must reflect the relevant prior accepted
enrolments, the accepted enrolment must be reflected in authorized gallery
state, and the issued entitlement must bind to that same decision. Later presentation and
status checks must preserve the binding. A query guarantee covers only its
three arguments: the probe $x$, the snapshot $G_t$, and the policy $\theta$.
The other conditions above lie outside it: the origin of $x$, the completeness
of $G_t$, the recording of the accepted enrolment, and the binding of the
entitlement. This is why we code them as separate obligations. We take the
enrolment authority's policy as given, without judging whether it is
reasonable. Each guarantor assignment records what evidence an outsider could
use to audit that authority's decisions, as documented, without judging whether
that evidence suffices.

The six obligations need not form a single public proof. A deployed system may
assign different obligations to a device, operator, committee, or public verifier.
Drawing on the composition conditions that BioBind~\cite{wang2026biobind} states
for connecting deduplication to authentication, we record whether the applicable interfaces refer to the same capture and
session, gallery and policy version, and required state change. For later
use, we also record the status evidence required at acceptance. These records
make the scope of each guarantee explicit without treating the classification of the six obligations
as a composition proof.

\subsection{Taxonomy of Guarantors}\label{sec:method:guarantors}

For each system and obligation, we classify the guarantor according to how
correctness is established: public verification (\gP), a committee (\gC),
attested hardware (\gH), or an operator (\gO). These four types describe
different trust dependencies, not a security ranking. Two further codes, \gU
and N/A, record cases to which no guarantor type can be assigned; they are
defined after the four types.

\begin{itemize}
  \item \gP (\emph{publicly verifiable}): any third party can check the
  correctness of the operation from public data, without trusting a single party
  or a threshold of parties, and the mechanism is specified or deployed.
  Public readability of a result is not sufficient.
  \item \gC (\emph{committee}): correctness depends on enough of $n$ parties
  being honest. We record the corruption model (semi-honest or malicious) and
  the threshold, including $n$-of-$n$ non-collusion.
  \item \gH (\emph{hardware}): correctness depends on device or enclave
  attestation that the relying party, or the public, can verify, or on attested
  data that enters a proof the relying party can check.
  \item \gO (\emph{operator}): correctness depends on a single operator, issuer,
  or trusted ledger node. Attestation that only the operator can verify is also
  coded \gO.
\end{itemize}

\paragraph{Codes without a guarantor type.}
\gU (\emph{publicly undescribed}) applies to an obligation that is present, but
whose complete guarantee the public material does not sufficiently specify; a
partial mechanism may be described. \gU records uncertainty about the guarantor,
not a vulnerability or the absence of a mechanism. N/A applies to an
obligation that is absent from the entry's analysis unit, for example when the
unit is a matching service that issues no credential. An obligation that
appears only in future plans is also N/A; an obligation that exists today and
is planned to improve is coded on its present mechanism.

\paragraph{Paths and variants.}
For a deployment, we assess together the paths that are enabled in the
configuration analysed and lead to the same acceptance result. Optional
external products and mutually exclusive design variants are recorded
separately. For an academic system, we distinguish the specified protocol from
a partial evaluation artifact rather than using one as evidence that the other
is implemented.

\paragraph{Auditability and failure impact.}
Each guarantor assignment also records two attributes. \emph{Auditability} states whether a third
party can detect a violation after the fact from public data, or whether only
the victim can. \emph{Failure impact} describes the reach of the capability
behind a failure: whether it can be repeated across accounts or state epochs,
or is limited to the affected person. For each assignment we record which party
would have to hold the capability and under what conditions it could repeat the
failure. We do not infer from a single example that the impact is either
limited to one person or reaches the whole population. When the public evidence
does not show whether the failure can be repeated, we record the impact as
undetermined (U).

\paragraph{Adversary and observation boundary.}
We consider failures by the actor that controls each obligation: a capture host may
substitute input, a query provider may miscompute or select a different
snapshot, a gallery maintainer may omit or insert records, an issuer may bind a
credential to another session, and a relying party may use stale credential status. A
committee or attested device changes which collusion or hardware assumption
is required; it does not erase the assumption. We classify what an external
relying party or auditor can check from the documented interface. We do not
infer that any named operator behaved maliciously, or that a hypothetical
failure is reachable in a deployed configuration.

\paragraph{Privacy dimensions.}
For every system we additionally record six privacy dimensions: which roles see
plaintext templates; whether credentials are unlinkable across relying parties;
whether the operator observes usage; what would additionally leak if
\linkref{L2} were made publicly verifiable; whether the capture device can infer
the long-term template; and how repeated attempts are limited. A dimension is
recorded as undetermined when the public record is insufficient, and the
additional leakage from a publicly verifiable \linkref{L2} is stated as
conditional on the mechanism and the observing role.

\subsection{Corpus}\label{sec:method:corpus}

We include a system as a \emph{core} system if (a) it performs, or specifies,
biometric 1:N deduplication to support one credential or entitlement per
person, (b) its public technical material allows us to fix a system, version,
workflow variant, and checking goal, and (c) at least one source is a
first-party specification, first-party code, or a paper. Entries outside the
core group need not meet (a). They are included for comparison but must still
meet (b) and (c).

Our October 2026 literature search examined work from 2017--2026 on biometric
deduplication, proof of personhood, and trust in digital identity, including
S\&P, EuroS\&P, USENIX Security, CCS, NDSS, PoPETs, FC, arXiv, and ePrint. We
selected systems and mechanisms to cover different settings and trust
dependencies; the search does not establish an exhaustive census, and the groups
are not a representative sample of deployments. The artifact's corpus table
records the candidates and the reasons for exclusion.

The 23 corpus entries fall into five groups. Eight core systems (deployed proof
of personhood, national and foundational ID, humanitarian registration, and
academic constructions) meet (a)--(c). One conditional entry performs biometric
1:N matching, but the credential or entitlement that enrolment grants is not
specified. Two non-biometric protocols enforce uniqueness without biometrics.
One partial infrastructure comparator covers only part of the path. Eleven
\emph{mechanism controls} solve adjacent problems, such as 1:1 authentication or
exact-set directories, and show what a particular check can establish.
Table~\ref{tab:working-matrix} lists the coded entries. We fix a
system/version/workflow-variant/checking-goal tuple for each corpus entry. Six
of the eight core systems have a guarantor type identified for both
\linkref{L1} and \linkref{L2}; these six enter the \emph{paired comparison},
which sets each system's \linkref{L1} guarantor type beside its \linkref{L2}
guarantor type to see whether they are of the same type. Humanode
(\linkref{L1}) and S-GYID (\linkref{L2}) lack sufficient public evidence for a
complete guarantee for one obligation and are reported separately. Non-biometric mechanisms
(e.g., \cite{maram2021candid,vozda2026pou}) are labelled and
never silently pooled with biometric deployments. Web~3.0 account
proposals that bind a biometric or personhood credential to an account without
specifying a 1:N check~\cite{wang2023account,wang2025zkbid} are adjacent
work and are not coded. We use SHE-Janus for the evaluated Janus variant and
WebAuthn Level 3 for the evaluated WebAuthn specification.

Both types in the paired comparison must come from the same analysis unit,
which must include a gallery-maintenance workflow. We separate deployed architecture, reference platform, and specified
paper protocol. A partial computation artifact cannot establish that a paper's
full registration workflow was implemented. An exact voter-roll lookup or key
directory is retained as a mechanism control rather than counted as biometric
person deduplication. For \linkref{L2}, a proof that a \emph{posted} transition
was computed correctly is recorded as a subguarantee; the \linkref{L2}
assignment also asks who
chooses, omits, and authorizes changes. For mechanism controls without a
biometric gallery, \linkref{L2} also evaluates the maintenance of a credential or
voter directory on which later acceptance depends; this is not a person-level
1:N check, and these entries stay outside the comparison of the six core systems.

\subsection{Evidence Protocol}\label{sec:method:evidence}

The coding tables record a value, source category, source links, and locator
for each cell; the verification table also keeps a short quotation from the
original source records. Locators identify a section and page or a
code commit, file, and line; quotations are limited to fifteen words.
Source categories distinguish first-party specifications and regulations,
first-party code, papers and official audits, secondary material, and
inference. Secondary material may corroborate but does not determine a value.
The initial records were assembled in October 2026 and revised after the
coding rules were adjudicated in November 2026; each corpus entry retains its
own version and workflow variant. Apparent conflicts between code
and documentation are assessed against that analysis unit.

Coding followed a written codebook. We completed the source review
and adjudicated all coding assignments and the claims reported in the paper.
The adopted codebook (version 1.3) integrates the original accepted
rules and the later scope rules that we adopted in November 2026
(analysis unit, paired-comparison denominator, scope of \linkref{L2}, absent
and undescribed obligations, evidence required for \gC, \gH, and \gP, and
uncertainty); changed cells are logged with their previous values. The 23
corpus entries yield 138 guarantor assignments and 138 privacy annotations, all of which we reviewed and
adjudicated.


\section{Analysis of the Six Obligations}\label{sec:links}

Each obligation can have its own guarantor, and whether an obligation applies
depends on the analysis unit of each corpus entry: a matching service may deduplicate without
issuing a credential, while an authenticator may check an enrolled user
without deduplicating a population. We code absent obligations as N/A. For
applicable obligations, we distinguish the evidence that checks an event from
the authority that decides whether the event occurs.

\begin{table*}[!th]
	\centering\scriptsize
	\setlength{\tabcolsep}{2.4pt}
	\caption{Guarantors for the six obligations, coded under codebook v1.3. Rows are obligations and columns are corpus entries; groups are core, cond.\ (conditional), protocol (non-biometric protocol), part.\ (partial), and control (mechanism control). \gP: publicly verifiable; \gC: committee; \gH: attested hardware; \gO: operator; \gU: publicly undescribed mechanism; --: absent from the entry's analysis unit. Only core systems enter the paired comparison in Section~\ref{sec:findings:population}, and then only when a guarantor type is identified for both \linkref{L1} and \linkref{L2}. World ID \linkref{L4} is coded for the ordinary v4 request, in which user-presence verification is off by default; an explicit presence request is recorded separately.}
	\label{tab:working-matrix}
	\begin{tabular}{lccccccccccccccccccccccc}\toprule
		& \multicolumn{8}{c}{core} & \multicolumn{1}{c}{cond.} & \multicolumn{2}{c}{protocol} & \multicolumn{1}{c}{part.} & \multicolumn{11}{c}{control} \\
		\cmidrule(lr){2-9}\cmidrule(lr){10-10}\cmidrule(lr){11-12}\cmidrule(lr){13-13}\cmidrule(lr){14-24}
		ID & \rotatebox{90}{World ID} & \rotatebox{90}{Humanode} & \rotatebox{90}{Aadhaar} & \rotatebox{90}{MOSIP} & \rotatebox{90}{SHE-Janus} & \rotatebox{90}{GYID} & \rotatebox{90}{S-GYID} & \rotatebox{90}{Kleros PoH} & \rotatebox{90}{BioZKFHE v2} & \rotatebox{90}{PoU} & \rotatebox{90}{CanDID} & \rotatebox{90}{EES/sBMS} & \rotatebox{90}{TRIP} & \rotatebox{90}{NYADID} & \rotatebox{90}{SEEMless} & \rotatebox{90}{BioABC-ZK} & \rotatebox{90}{zkSABER} & \rotatebox{90}{PEUAP-W3} & \rotatebox{90}{zk-creds} & \rotatebox{90}{WebAuthn Level 3} & \rotatebox{90}{SARA} & \rotatebox{90}{World SMTB} & \rotatebox{90}{CryptoPoP} \\\midrule
		\linkref{L0} & \mc{O} & \mc{O} & \mc{O} & \mc{O} & \mc{O} & \mc{C} & \mc{C} & \mc{C} & \mc{U} & \mc{O} & \mc{O} & \mc{O} & \mc{N/A} & \mc{N/A} & \mc{N/A} & \mc{N/A} & \mc{U} & \mc{U} & \mc{O} & \mc{N/A} & \mc{N/A} & \mc{N/A} & \mc{N/A} \\
		\linkref{L1} & \mc{C} & \mc{U} & \mc{O} & \mc{O} & \mc{C} & \mc{P} & \mc{P} & \mc{C} & \mc{C} & \mc{P} & \mc{C} & \mc{O} & \mc{N/A} & \mc{N/A} & \mc{N/A} & \mc{N/A} & \mc{N/A} & \mc{N/A} & \mc{N/A} & \mc{N/A} & \mc{N/A} & \mc{N/A} & \mc{N/A} \\
		\linkref{L2} & \mc{O} & \mc{O} & \mc{O} & \mc{O} & \mc{O} & \mc{C} & \mc{U} & \mc{C} & \mc{O} & \mc{U} & \mc{U} & \mc{O} & \mc{O} & \mc{N/A} & \mc{O} & \mc{N/A} & \mc{U} & \mc{O} & \mc{P} & \mc{O} & \mc{O} & \mc{N/A} & \mc{N/A} \\
		\linkref{L3} & \mc{O} & \mc{O} & \mc{O} & \mc{O} & \mc{U} & \mc{C} & \mc{C} & \mc{C} & \mc{N/A} & \mc{P} & \mc{C} & \mc{O} & \mc{N/A} & \mc{N/A} & \mc{N/A} & \mc{N/A} & \mc{N/A} & \mc{N/A} & \mc{N/A} & \mc{N/A} & \mc{N/A} & \mc{N/A} & \mc{N/A} \\
		\linkref{L4} & \mc{N/A} & \mc{N/A} & \mc{O} & \mc{O} & \mc{N/A} & \mc{N/A} & \mc{N/A} & \mc{N/A} & \mc{N/A} & \mc{N/A} & \mc{N/A} & \mc{O} & \mc{N/A} & \mc{N/A} & \mc{N/A} & \mc{O} & \mc{U} & \mc{N/A} & \mc{O} & \mc{O} & \mc{H} & \mc{N/A} & \mc{N/A} \\
		\linkref{L5} & \mc{O} & \mc{O} & \mc{O} & \mc{O} & \mc{N/A} & \mc{C} & \mc{U} & \mc{U} & \mc{N/A} & \mc{O} & \mc{C} & \mc{U} & \mc{O} & \mc{O} & \mc{O} & \mc{N/A} & \mc{N/A} & \mc{O} & \mc{P} & \mc{O} & \mc{U} & \mc{N/A} & \mc{U} \\
		\bottomrule\end{tabular}
\end{table*}

\subsection{Enrolment Capture (\linkref{L0})}

The \linkref{L0} assignments distinguish who can establish the origin of a template.
In Janus, the registration station obtains a biometric template by reading
and processing a sample from the person being enrolled. The station has
access to the plaintext biometric data and is trusted to delete them after
registration~\cite{edalatnejad2023janus}. This deletion assumption concerns
privacy. For \linkref{L0}, we ask what establishes the template's origin.
The biometric provider participates in the deduplication query, but this
participation does not independently establish that the query input came
from the claimed capture process. We therefore identify the registration
station as the capture guarantor and code \linkref{L0} as \gO.

GYID assigns
the corresponding judgment to on-site authorities and their endorsement
requirements, yielding \gC~\cite{lafourcade2019gyid}. Publicly checking their
signatures establishes the endorsements, while the correspondence between
the measured person and the submitted representation remains with the
authorities and their trusted devices.

These assignments concern the origin of the biometric input used in later checks.
Presentation-attack detection instead asks whether a sensor is observing a
live person rather than a spoof. We record the capture guarantor without
treating either an endorsement or a later match as a liveness measurement.

\subsection{Deduplication Query (\linkref{L1})}

The query obligation is conditional on a specified probe, gallery snapshot,
similarity function, threshold, and search coverage. The system should
return ``no match'' only when no qualifying gallery entry matches under
those parameters. Trust can lie with one matcher, a committee computing over
secret-shared data, attested code, or a proof that third parties can check.
Privacy-preserving proposals such as Janus and BioZKFHE place the comparison
inside cryptographic computation, but their published guarantees have
different trust and verification models~\cite{edalatnejad2023janus,
xin2026biozkfhe}. We code the actual guarantor rather than equating
encryption with public verifiability.

The coded \gC values for World ID and Janus concern committee-based
comparison, whereas the \gP values of GYID and S-GYID concern an exact public
check on a supplied fingerprint representation and active
set~\cite{bloemen2024ampc,edalatnejad2023janus,lafourcade2019gyid,zaghdoudi2026sgyid}.
These codes therefore describe different comparison tasks. \gP does not establish that varying samples of one person
map to the same representation, and \gC does not identify who selected the
\blue{gallery records} searched. We retain those conditions alongside the codes and
compare the query and maintenance roles in
Section~\ref{sec:findings:population}.

\subsection{Gallery Maintenance (\linkref{L2})}

The gallery-maintenance obligation concerns what the query is \emph{about}. An accepted
enrolment should enter the gallery; an operator should not silently omit it,
add an invented person, remove a record without authorization, or change the
population during migration. These errors persist across later queries. A
committed root does not determine which records ought to be under it. A
proof that a posted Merkle update was executed correctly establishes a
useful transition property, but need not establish that the update was
authorized or complete.

In SEEMless, public auditors check that new directory versions preserve
previously committed entries while allowing new key versions to be
added~\cite{chase2019seemless}. This check does not establish who authorized
each addition. In a hidden biometric
gallery, an outsider may not be able to enumerate entries. Secret sharing
and homomorphic encryption protect templates but leave separate needs for
authorization, completeness, continuity, and state freshness. A
committee-signed root changes the guarantor only insofar as committee
members independently check those obligations. We ask \emph{who selects and
authorizes changes} as well as \emph{who executes them}. When a mechanism
proves only that posted transitions were computed correctly, we record that
check as a subguarantee and keep any unresolved scope or governance
conditions with the assignment.

\subsection{Issuance Binding (\linkref{L3})}

Janus illustrates why template continuity and credential binding need
separate evidence. Its registration procedure adds the template used in
the preceding membership query, and its overall aid workflow includes
delivery of a registration proof~\cite{edalatnejad2023janus}. The specified
protocol does not give the proof structure and acceptance checks needed to
establish that the proof's subject or key belongs to the sampled person. We
therefore code \linkref{L3} as \gU, while recording that the inserted template is the one
that was queried.

More generally, an issuer signature authenticates the issuer's statement;
the \linkref{L3} obligation concerns how that statement relates to the deduplicated
input. Protected
derivation from one capture or a checked relation between private
representations can supply binding evidence, as formalized in
BioBind~\cite{wang2026biobind}. Publishing a common identifier may simplify
the check while linking enrolment and use. A standalone matching service
that specifies no issuance is coded N/A for \linkref{L3}; it is not an incomplete
credential protocol.

\subsection{Re-authentication (\linkref{L4})}

The \linkref{L4} assignments differ in both applicability and evidence. The ordinary
World ID v4 request does not require user-presence verification and is coded N/A;
an explicit presence request is a separate path~\cite{worldidkitfixed}.
SARA's specified authorization path is \gH because the relying party checks
hardware evidence and key-use conditions~\cite{imran2022sara}. WebAuthn's
biometric path is coded \gO under its documented local-verification and
fallback conditions~\cite{webauthnfixed}. Section~\ref{sec:findings:provenance}
compares these acceptance requirements in detail. A product-wide label such
as ``biometric authentication'' would erase these differences.

Re-authentication and deduplication answer different questions. A 1:1 check
can bind today's presenter to an enrolled record while the original 1:N
check may not have established that the record was unique. Strong
deduplication cannot prevent later credential sharing without a
presentation-time binding. This separation matters where a token is checked
at distribution but population deduplication belongs to another
component~\cite{wang2023nyadid}.

\subsection{Credential Lifecycle (\linkref{L5})}

Revocation, expiry, renewal, and recovery must have their intended meaning
\emph{when a relying party accepts} a credential. A revocation event is
insufficient if an offline verifier accepts an older root; an online check
is insufficient if it does not cover the credential form presented. The
acceptance path needs a stated freshness bound and a source of current
status. A proof against committed status can make verification public, but
the status authority still decides which credentials to revoke. Privacy
mechanisms must also limit linkability introduced by status checks.

World ID v4 illustrates the split within lifecycle support: expiry can be
checked by the verifier, while renewal eligibility remains an issuer
decision, yielding \gO for the complete \linkref{L5} obligation~\cite{worldv4fixed}.
Removing a gallery record belongs to \linkref{L2} and need not invalidate every
credential form accepted at \linkref{L5}. The comparison therefore records the status
operation and the acceptance check that enforces it, rather than treating
all deletion, recovery, and expiry mechanisms as equivalent revocation.

\subsection{What Different Parties Can Observe}\label{sec:links:privacy}

The privacy records separate access to biometric material from observation
of registration or use. Table~\ref{tab:privacy-roles} presents three
contrasts from the privacy annotations. SHE-Janus protects the stored gallery under
its stated assumptions while the registration station sees the current
sample. SARA keeps the long-term template at the trusted local matcher,
while the authorization server participates in each use. The zk-creds
passport path separates the parties that see a photograph from those that
receive commitments and proofs. Thus neither protected computation nor a
private template determines who can observe an interaction.

\begin{table}[t]
\centering\small
\caption{Biometric access and interaction visibility in fixed paths.
SHE-Janus is a core biometric deduplication system; SARA and zk-creds are mechanism controls.
These entries compare observers, not privacy scores.}
\label{tab:privacy-roles}
\begin{tabular}{@{}>{\raggedright\arraybackslash}p{0.16\columnwidth}>{\raggedright\arraybackslash}p{0.37\columnwidth}>{\raggedright\arraybackslash}p{0.39\columnwidth}@{}}
\toprule
System & Biometric access & Interaction visibility \\
\midrule
SHE-Janus~\cite{edalatnejad2023janus} & Registration station reads the current sample; stored gallery is encrypted. & Station sees enrolment and result; biometric provider sees queries, not the membership bit. \\[3pt]
SARA~\cite{imran2022sara} & Trusted local matcher handles the template; server receives certificates and signatures. & Server participates in each authorization; client operating system can observe application interactions. \\[3pt]
zk-creds~\cite{rosenberg2023zkcreds} & Holder's phone and in-person checker see the photograph; new issuer need not receive it. & Issuer need not join every credential presentation; credential-specific update requests can reveal timing and linkage. \\
\bottomrule
\end{tabular}
\end{table}

The observing role also determines what an audit adds. Janus does not
specify visibility of later aid collection; its registration observations
cannot be extended to every redemption. In zk-creds, requesting updated
authentication paths can reveal an association that is absent from a
standalone credential presentation, with broadcast updates providing a different
path~\cite{rosenberg2023zkcreds}. Our records retain these workflow conditions
and distinguish existing disclosure from the conditional disclosure of a
proposed audit. Section~\ref{sec:findings:membership} examines that distinction
for public directory checks.


\section{Cross-Cutting Findings}\label{sec:findings}

The comparisons answer the three questions posed in the introduction:
\blue{how responsibilities for the deduplication query and gallery maintenance are
divided, which authorization facts an external verifier can check, and which
biometric and status checks a relying party requires before accepting a credential.} Table~\ref{tab:working-matrix} presents the guarantor assignments for all
23 corpus entries, using the groups defined in
Section~\ref{sec:method:corpus}. Table~\ref{tab:f1-pairs} reports the guarantor types for \linkref{L1} and \linkref{L2} in the six
core systems with both types identified, together with their source contexts. We first explain the
cross-system differences, then use local demonstrations to illustrate the
obligations that must connect across interfaces.

\subsection{\blue{The Same Type of Guarantor Can Hide Different Responsibilities}}\label{sec:findings:population}

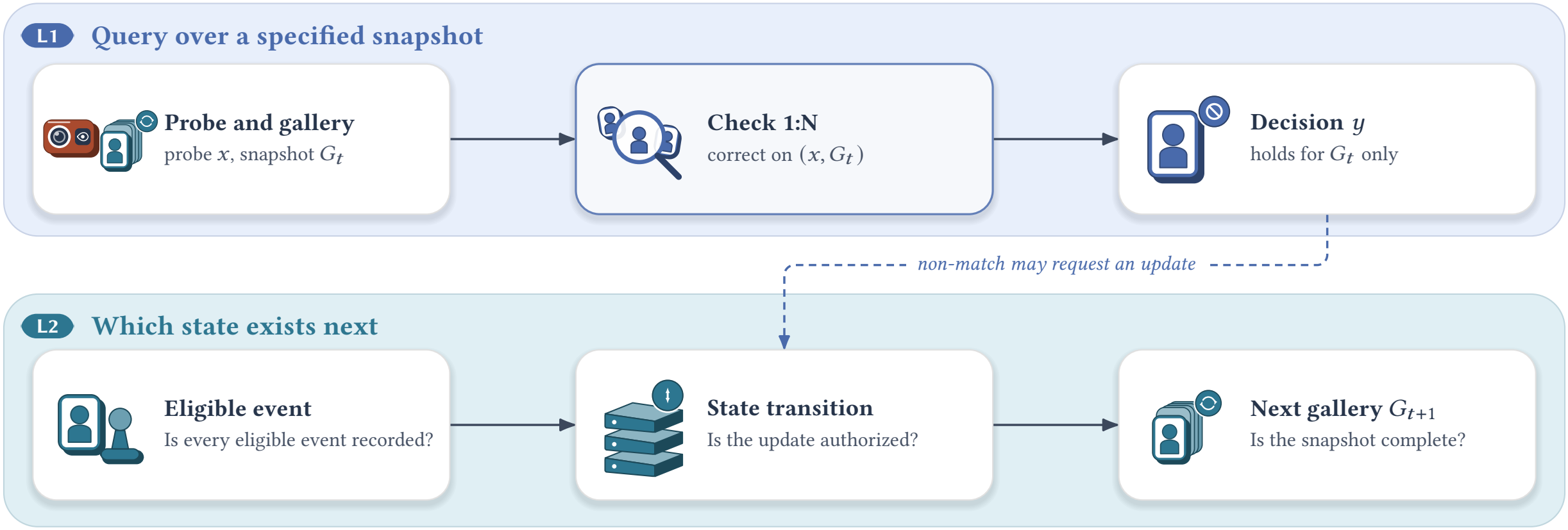
\begin{figure*}[t]
	\centering
	\begin{tikzpicture}[
		x=1cm, y=1cm,
		card/.style={draw=black!12, rounded corners=7pt, fill=white,
			minimum width=4.3cm, minimum height=1.55cm, inner sep=0pt},
		keycard/.style={card, draw=sokBlueLine!85, line width=0.6pt,
			fill=sokBlueLine!5},
		tag/.style={rounded corners=4.6pt, inner xsep=4.5pt, inner ysep=1.6pt,
			font=\bfseries\scriptsize, text=white, fill=sokBlueLine},
		nohyph/.style={execute at begin node={\hyphenpenalty=10000\exhyphenpenalty=10000}},
		phase/.style={font=\bfseries\small, text=sokBlueLine, anchor=west,
			text height=1.6ex, text depth=0.3ex},
		cardtext/.style={anchor=west, text width=2.85cm, align=flush left, inner sep=0pt,
			text=sokInk, nohyph},
		flow/.style={-{Latex[round, length=2mm]}, draw=sokInk!90, line width=0.65pt},
		dependency/.style={-{Latex[round, length=1.8mm]}, draw=sokBlueLine,
			dash pattern=on 2.2pt off 1.6pt, line width=0.65pt, rounded corners=3pt}
		]
		\def\ya{0}
		\def\yb{-2.95}
		\begin{scope}[on background layer]
			\draw[draw=sokBlueLine!30, fill=sokBlue, rounded corners=10pt]
			(-2.45,-1.00) rectangle (13.65,1.40);
			\draw[draw=sokBlueTwoLine!30, fill=sokBlueTwo, rounded corners=10pt]
			(-2.45,-4.00) rectangle (13.65,-1.60);
			\foreach \x in {0, 5.6, 11.2}
			\foreach \y in {\ya, \yb}
			\foreach \k in {0.4,0.8,1.2,1.6,2.0}
			\fill[black, opacity=0.022, rounded corners=7pt+\k pt]
			([xshift=-\k pt, yshift=-1.3pt-\k pt]\x-2.15,\y-0.775)
			rectangle ([xshift=\k pt, yshift=-1.3pt+\k pt]\x+2.15,\y+0.775);
		\end{scope}
		\node[tag] at (-2.0,1.07) {\linkref{L1}};
		\node[phase] at (-1.66,1.07) {Query over a specified snapshot};
		\node[tag, fill=sokBlueTwoLine] at (-2.0,-1.93) {\linkref{L2}};
		\node[phase, text=sokBlueTwoLine] at (-1.66,-1.93) {Which state exists next};
		\node[card]    (input)  at (0,\ya)   {};
		\node[keycard] (query)  at (5.6,\ya) {};
		\node[card]    (answer) at (11.2,\ya) {};
		\node[card]    (event)  at (0,\yb)   {};
		\node[card]    (update) at (5.6,\yb) {};
		\node[card]    (next)   at (11.2,\yb) {};
		\node[inner sep=0pt] at (-1.76,\ya)
		{\SokIcon{l0}{0.62cm}};
		\node[inner sep=0pt] at (-1.16,\ya)
		{\SokIcon{l2}{0.66cm}};
		\node[inner sep=0pt] at (5.6-1.45,\ya)
		{\SokIcon{l1}{0.95cm}};
		\node[inner sep=0pt] at (11.2-1.45,\ya)
		{\SokIcon{q0}{0.95cm}};
		\node[inner sep=0pt] at (-1.45,\yb)
		{\SokIcon{q1}{0.95cm}};
		\node[inner sep=0pt] at (5.6-1.45,\yb)
		{\SokIcon{q2}{0.95cm}};
		\node[inner sep=0pt] at (11.2-1.45,\yb)
		{\SokIcon{l2}{0.80cm}};
		\foreach \x/\y/\t/\n in {
			0/\ya/{Probe and gallery}/{probe $x$, snapshot $G_t$},
			5.6/\ya/{Check 1:N}/{correct on $(x, G_t)$},
			11.2/\ya/{Decision $y$}/{holds for $G_t$ only},
			0/\yb/{Eligible event}/{Is every eligible event recorded?},
			5.6/\yb/{State transition}/{Is the update authorized?},
			11.2/\yb/{Next gallery $G_{t+1}$}/{Is the snapshot complete?}} {
			\node[cardtext] at (\x-0.80,\y)
			{{\bfseries\footnotesize\t\par}\vspace{2pt}{\scriptsize\color{sokInk!85}\n\par}};
		}
		\draw[flow] (input.east) -- (query.west);
		\draw[flow] (query.east) -- (answer.west);
		\draw[flow] (event.east) -- (update.west);
		\draw[flow] (update.east) -- (next.west);
		\draw[dependency] (answer.south) -- (11.2,-1.30) -| (update.north);
		\node[font=\scriptsize\itshape, text=sokBlueLine, fill=white,
		inner xsep=3pt, inner ysep=1pt] at (8.4,-1.30)
		{non-match may request an update};
	\end{tikzpicture}
	\caption{A query guarantee is conditional on its probe and gallery
		snapshot (upper panel): the decision $y$ holds for $G_t$ only. It does not
		answer the questions in the lower panel: whether every eligible event is
		recorded, whether an update is authorized, and whether the next snapshot
		is complete. The dashed arrow marks that a non-match may request an update
		without guaranteeing one. A proof of a posted transition can check part of
		\linkref{L2}, while selection and omission remain separate obligations.}
	\Description{Two horizontal rows of three cards, each row in its own
		shaded panel. The upper panel, labeled L1 and tinted light blue, shows a
		probe and gallery snapshot (x, G_t), a one-to-many check that is correct on
		(x, G_t), and a decision y that holds for G_t only; the check card is
		outlined. The lower panel, labeled L2 and tinted light teal, shows an
		eligible event, a state transition, and the next gallery G_{t+1}, each with
		a question: is every eligible event recorded, is the update authorized, and
		is the snapshot complete. Arrows connect the cards in each row. A dashed
		arrow labeled ``non-match may request an update'' runs from the decision to
		the state transition. Each card has an icon.}
	\label{fig:query-state-boundary}
\end{figure*}

\begin{table}[t]
  \caption{Paired \linkref{L1}/\linkref{L2} guarantor types within each of six core
  systems, using the same analysis unit for both obligations. \gP, \gC, and \gO identify the documented
  guarantor, not observed failures, and are not ranked. Academic rows represent
  specified protocols, not complete deployed implementations.}
  \label{tab:f1-pairs}
  \centering\small
  \begin{tabular}{llcc}
    \toprule
    System & Source context & L1 & L2 \\
    \midrule
    World ID & deployed architecture & C & O \\
    Janus & paper protocol & C & O \\
    GYID & paper protocol & P & C \\
    Aadhaar & official workflow & O & O \\
    MOSIP & reference platform & O & O \\
    Kleros PoH & deployed contracts & C & C \\
    \bottomrule
  \end{tabular}
\end{table}

Figure~\ref{fig:query-state-boundary} illustrates the separate query and
gallery-maintenance obligations. In
Table~\ref{tab:f1-pairs} the guarantor type differs between \linkref{L1} and
\linkref{L2} in three of six systems and is the same in three. The World ID
architecture and code describe an MPC comparison service alongside
operator-controlled enrolment requests~\cite{bloemen2024ampc,worldwhitepaper},
and Janus specifies committee-based private queries with separately controlled
enrolment state~\cite{edalatnejad2023janus}. In GYID, activation checks a
public registry for an existing record, but revoking a lost key still depends on
on-site authorities~\cite{lafourcade2019gyid}. In the other three systems one type
covers both obligations: the Aadhaar audit and MOSIP's reference platform document
operator-governed biometric workflows~\cite{cag2021aadhaar,mosipabis2021}, and
Kleros PoH relies on a community dispute process and multi-party governance at
both~\cite{pohv2contracts}. A shared type does not mean
that one party guarantees both obligations. Table~\ref{tab:f1-pairs} does not
rank \gP, \gC, and \gO, and its six rows are deliberately heterogeneous, so they
cannot establish deployment prevalence.

The shared \gC/\gO pair in World ID and Janus hides different responsibilities.
In the fixed World ID architecture, the multiparty service executes state
changes while upstream request services authorize deletion, reset, and
recovery; this does not give an individual MPC node arbitrary write
authority~\cite{worldirisfixed}. In Janus, the registration station supplies
the searched database and inserts new templates, while the biometric
provider participates in comparison and key rotation~\cite{edalatnejad2023janus}.
MOSIP's \gO/\gO pair describes yet another workflow: its automated biometric identification system (ABIS) interface requires
queued insertions to be reflected in subsequent identification, and the
reference platform also has routes that restrict the candidate gallery or
use adjudication~\cite{mosipabis2021,mosipregistrationfixed}. Its ordinary
new-registration path inserts before identification. The six obligations do not prescribe one execution order; the
pair of codes must be read with the roles and workflow that justify it.

The comparison therefore requires both the guarantor types and the roles
behind them: who supplies the searched records, who approves a change, and
who applies it. BioZKFHE likewise specifies evaluation over a committed
snapshot separately from gallery updates~\cite{xin2026biozkfhe}. Replacing
the comparison mechanism changes only the responsibilities covered by the new
mechanism's statement and interface; the remaining roles still need to be identified.

Humanode and S-GYID are core systems excluded from the paired comparison,
because one obligation is
publicly undescribed: Humanode's documentation describes a confidential VM that
compares a new user with earlier registrations~\cite{humanodebiomapper2026} but
does not say how a receiver verifies that an answer came from that program
(\linkref{L1}), and S-GYID does not specify who may first invalidate a
record~\cite{zaghdoudi2026sgyid} (\linkref{L2}). BioZKFHE, a paper protocol,
is a conditional entry because the credential or entitlement that its
enrolment grants is not specified; it does not enter the paired comparison.
Several other entries in Table~\ref{tab:working-matrix} need a note. PoU's
\linkref{L2} is \gU because the first invalidation of a registry record is not
specified, not because the target design lacks revocation. CanDID's
\linkref{L2} is \gU because the constraint that ties a successful issuance to the
state used for later issuance is not fully specified, although each node writes a
local table. The Semaphore Merkle Tree Batcher (World SMTB) is kept as a
mechanism control: its specified tree transitions
are publicly verifiable~\cite{worldsmtb}, with Groth16 proofs that rely on a
trusted setup ceremony~\cite{smtbceremony}, but it specifies no authoritative
eligibility directory or admission duty, so its obligations are N/A and the
posted-transition check remains a subguarantee. The \linkref{L2} entries for
WebAuthn, SARA~\cite{imran2022sara}, PEUAP-W3, and TRIP evaluate the credential or
voter directory on which acceptance depends, not a person-level 1:N gallery.

\subsection{Public Verification Depends on the Authorization Evidence}\label{sec:findings:membership}

SEEMless and zk-creds illustrate different scopes of public verification.
They are directory and credential mechanisms included as mechanism controls,
not biometric deduplication systems. In SEEMless, a key change adds a new
version rather than overwriting the previously committed key record.
Auditors verify update proofs for the underlying append-only sets: existing
entries must remain unchanged, while new entries may be added. They also
check that each epoch's set commitments are added to the hash chain.
Thus, a user's current key can change while the committed key history
remains intact. Users must still check that the keys in their histories are
the ones they chose; account authentication and key-change authorization
remain separate responsibilities~\cite{chase2019seemless}.

In the fixed zk-creds issuance path, published issuance requests and roots
allow third parties to check the specified issuance evidence and reconstruct
the credential forest~\cite{rosenberg2023zkcreds}. Accordingly, we code
the complete directory-maintenance obligation (\linkref{L2}) as \gO for SEEMless and \gP for
zk-creds; the \gO value does not discard SEEMless's publicly verifiable
preservation of committed history.

The decisive distinction is the fact being verified. A new key version
could be appended without altering any earlier entry, yet still lack the
account holder's authorization. Checking that history is preserved does
not establish that the holder requested the addition; the holder's own
checks use knowledge of which keys they chose. Publishing enough evidence to check the specified
issuance authorization, as in the zk-creds path, extends what the public
statement covers. Neither the presence of an operator nor the use of zero knowledge
settles this question. World ID provides a biometric counterpart to this
division of responsibility: its state-processing mechanisms do not replace
the upstream business authorization identified in
Section~\ref{sec:findings:population}. World SMTB is a different kind of
mechanism control: it proves supplied batch transitions but does not itself specify
the authoritative enrolment population, so its \gP subguarantee must not be
promoted to a complete \linkref{L2} assignment.

Auditability further distinguishes the verifier from the person affected.
In SEEMless, the holder can compare their key history with their own choices;
the public update proofs do not tell an outsider which keys the holder
actually chose. In
zk-creds, third parties can check published issuance evidence, but this
capability does not imply that every credential verifier performs the audit
before acceptance~\cite{chase2019seemless,rosenberg2023zkcreds}. Our failure-impact
records therefore track which party can repeat a faulty operation
and which checks constrain its effects. A party retaining directory-write
authority may affect successive records or epochs; public detection limits
acceptance only when its results are acted upon. These are conditional
consequences of the documented interfaces, not measured failure rates.

The privacy consequence also depends on the evidence. SEEMless's existing
audit reveals per-epoch update counts without requiring publication of the
whole directory~\cite{chase2019seemless}. In the fixed zk-creds path, checking
already published issuance evidence need not disclose additional names,
birth dates, or photographs~\cite{rosenberg2023zkcreds}. Additional request
logs or identity mappings would require their own leakage analysis. The
comparison therefore asks which missing fact an audit must establish and
what new information that requires, rather than assuming that broader
verification always requires a more exposed gallery.

\subsection{Acceptance Conditions Determine the Effective Guarantee}\label{sec:findings:provenance}

A system's biometric features do not identify what each relying party
requires. In the fixed World ID v4 ordinary request, user-presence
verification is off by default, so that path is coded N/A for biometric
re-authentication. An explicit presence request has a different acceptance
condition~\cite{worldidkitfixed}. This distinction does not imply that
World ID lacks face authentication. WebAuthn likewise separates assertion
verification from how local user verification is performed: biometric,
PIN, and other allowed paths cannot all be interpreted as fresh biometric
evidence~\cite{webauthnfixed}. Its coded biometric path and the applicable
fallbacks must therefore be read together.

SARA provides a contrast among the mechanism controls. Its relying party checks
hardware evidence and key-use conditions, and its specified biometric
authorization path excludes PIN/password fallback~\cite{imran2022sara}.
These checks justify \gH for \linkref{L4} under SARA's user-confirmation and timing
assumptions; the presence of trusted hardware alone would not do so. The
classification does not assert that its prototype has been fully audited
or that it implements population deduplication. Together, these systems show
why we fix an accepted workflow before assigning a guarantor, rather than
assign a single guarantee to every use of a product.

Acceptance-time status needs the same precision. In World ID v4, signed
expiry conditions can be checked in the proof and verifier, while renewal
eligibility remains an issuer decision. Removing a gallery entry, renewing
a credential, and recovering an account are distinct operations~\cite{worldv4fixed}.
Consequently, an \linkref{L2} deletion does not itself establish that an issued
credential is rejected at \linkref{L5}. A claim of lifecycle support must identify
the state change, the accepted credential form, and the check connecting
them. This is a comparison of specified obligations, not evidence that an
examined deployment accepts revoked credentials.

\subsection{Local Illustrations of Composition Obligations}\label{sec:findings:demos}

The system comparisons concern documented responsibilities and evidence.
The following synthetic examples illustrate why those responsibilities must
connect. BioBind analyses a snapshot race in which two sessions for the same
person both obtain a correct non-match against $G_t$, yet both finalize
after one has changed the gallery~\cite{wang2026biobind}. Serializing
admission or rejecting stale decisions can exclude this interleaving.
This conditional example does not establish that any surveyed implementation
permits it.

We also provide seven local demonstrations, whose
conditions and isolated obligations are summarized in Table~\ref{tab:demo-cases}. Each builds a weak composition in a small
synthetic model and shows an implication that fails under stated assumptions.
They use locally written or adapted code and generated inputs: A1, A2, and A7 run on a
transparent plaintext model of gallery semantics, and A3--A6 on local contracts
and an in-process test chain, with a genuine Groth16 proof checked for comparison in A3--A5.
A recorded run of 28 October 2026 used one local command for all seven cases,
checked twelve explicit conditions, and recorded script and result hashes; we
rechecked the conditions and hashes against the saved results but did not rerun
the experiments. The A3--A7 scripts are adapted from
BioBind's public artifact~\cite{wang2026biobind}. No third-party endpoint, real biometric
sample, or public network is involved. Each case states its own condition; none
shows that a duplicate identity arose in a deployed system.

\begin{table}[t]
\centering\small
\caption{Local demonstrations and the obligation each isolates. A weak
composition that is accepted here is a counterexample to an implication under
its stated assumptions, not an attack on a surveyed system.}
\label{tab:demo-cases}
\begin{tabular}{@{}>{\raggedright\arraybackslash}p{0.27\columnwidth}@{\hspace{6pt}}p{0.68\columnwidth}@{}}
\toprule
Case & Condition and obligation isolated \\
\midrule
A1 ghost admission & Under a fixed authorization policy, a record without the required approval enters later use; this does not show that no real person exists. \\[1pt]
A2 omission & For an event that policy requires to be recorded, a gallery omission lets a later query correctly return no-match; an unissued entitlement is not by itself a duplicate. \\[1pt]
A3 substitution & Object A passes its check, but issuance does not check the binding and grants the entitlement to B; different identifiers do not by themselves show different people. \\[1pt]
A4 blind signing & An input that did not pass through the modelled source is validly signed by an approver; approval does not imply provenance. \\[1pt]
A5 historical acceptance & A credential is revoked at $t_1$, yet an authorization cached at $t_0$ still approves a new protected operation at $t_2$; a past signature that remains verifiable is not a revocation failure. \\[1pt]
A6 policy drift & Under two policies for one stated predicate, the same input is rejected under the approved policy but accepted under the other; a fixed circuit or key may bind the threshold. \\[1pt]
A7 migration omission & A record that must be kept is missing from the adopted new state; a quorum guard must check the old state and the migration policy, and every acceptable endorsement set must contain an honest checker. \\
\bottomrule
\end{tabular}
\end{table}


\section{Design Space}\label{sec:design}

The framework of six obligations organizes design choices by the obligation they
address and the evidence they provide. Table~\ref{tab:design} presents
representative mechanisms alongside their privacy and operational costs and
the residual questions they leave open. The three findings guide how to read these choices:
identify the roles behind a mechanism, determine which authorization facts
its evidence covers, and specify the conditions enforced at acceptance.
The lessons below turn those comparisons into design decisions.

\begin{table*}
  \caption{Design choices by obligation. A mechanism in one row does not, by
  itself, answer the residual question in another row.}
  \label{tab:design}
  \small
  \begin{tabular}{lp{0.30\textwidth}p{0.29\textwidth}p{0.27\textwidth}}
    \toprule
    ID & Mechanisms that can provide evidence & Privacy and operational cost & Residual question \\
    \midrule
    \linkref{L0} & Device attestation, protected capture, session-bound sensor signatures & Hardware provisioning and trust in the capture endpoint & Was the measured person the claimed enrollee, and was this the input later compared? \\
    \linkref{L1} & MPC, fully homomorphic encryption with checked evaluation, attested matching & Compute and communication cost; secret-sharing or enclave assumptions & Were the probe, threshold, search coverage, and gallery snapshot the intended ones? \\
    \linkref{L2} & Transparent logs, authenticated dictionaries, independently checked update receipts, committee-confirmed roots & Public updates can reveal membership or timing; hidden galleries make audits harder & Who chooses eligible entries, prevents omissions, authorizes removals, checks migration, and rejects stale query snapshots? \\
    \linkref{L3} & Protected same-session derivation, signed transaction context, proof of cross-representation consistency & A common binding can become a correlation handle; protected processing adds hardware trust & Is the issued credential tied to the exact input that passed deduplication? \\
    \linkref{L4} & Attested 1:1 matching, fresh capture signature, zero-knowledge match proof & Sensor trust or proof cost; presentation can reveal timing and use & Does the relying party receive evidence about a fresh probe and the enrolled person? \\
    \linkref{L5} & Online status, short-lived credentials, committed revocation state, accumulators & Online availability; status checks or stable handles may link uses & Is the checked state fresh for this acceptance path and credential form? \\
    \bottomrule
  \end{tabular}
\end{table*}

\paragraph{What the available performance figures measure.}
The literature reports costs for different query tasks and hardware, so we
keep their units visible rather than ranking systems by a single runtime.
SHE-Janus (arXiv v1) reports 40\,s of registration-station computation and
56\,MiB for deduplicating two iris samples against about 8,000 recipients, on an
Intel i7-8650U laptop with 16\,GiB of RAM and single-core membership
computation~\cite{edalatnejad2023janus}.
Bloemen et~al.'s MPC study (arXiv v2) reports 4.29 billion iris-code comparisons per second in a
three-party setting with eight H100 GPUs per party; this is comparison
throughput, not end-to-end enrolment latency~\cite{bloemen2024ampc}.
BioZKFHE v1 reports roughly 22--44\,s proof-verified runtime for 10,000--40,000
templates on a dual-Xeon server and excludes face detection, feature
extraction, and contract gas, which it reports separately~\cite{xin2026biozkfhe}. The exact source, scale, hardware, and
scope of each number appear in the accompanying cost ledger. None of these
figures measures the cost of enforcing complete, authorized gallery admission
under our \linkref{L2} definition; hence they cannot establish an efficiency
ranking for the full identity chain.

\paragraph{A minimum claim record.}
The comparison suggests a concrete reporting unit for a system that advertises
uniqueness: state (i) the person or entitlement whose uniqueness is claimed,
(ii) the capture and enrolment path, (iii) the query statement and the party
that chooses its probe, threshold, coverage, and snapshot, (iv) the rule and
evidence for admitting, removing, and migrating gallery entries, (v) the
binding from the accepted query to the issued credential or entitlement, and (vi) the
presentation and status paths that a relying party actually accepts. For
each item, name the verifier, the version or epoch it sees, and what a failed
or unavailable check permits. This record makes the scope of the claim inspectable: a third party can
identify the supplied evidence and the obligations delegated to another
actor. Reporting those obligations does not itself prove them or require
publication of the gallery.

\subsection{Lessons for System Design}\label{sec:design:lessons}

\paragraph{Specify responsibilities before replacing a mechanism.}
The World ID, Janus, and MOSIP comparison in
Section~\ref{sec:findings:population} shows why a guarantor code needs a
corresponding allocation of work. Name who selects the \blue{gallery records for the query},
authorizes admission and removal, and applies state changes. When replacing
a matcher with MPC, attested execution, or a public proof, state which of
these responsibilities the new mechanism covers and which remain elsewhere.
Also specify when an enrolment decision takes effect: the snapshot race
analysed in BioBind~\cite{wang2026biobind} motivates checking concurrent
decisions and updates together. Evaluate the cost of maintaining that
workflow, including waiting or retries, alongside isolated query latency.

\paragraph{Match audit evidence to the authorization rule.}
The SEEMless/zk-creds comparison in
Section~\ref{sec:findings:membership} turns ``publicly verifiable'' into a
specific design question: can a verifier establish the required
authorization, or only that new versions preserve previously committed
history? Define the
authorized event, who may approve it, and the evidence available to the
checker. If approval remains an operator decision, make that dependency
explicit even when the resulting update has a public proof. Assess privacy
against the evidence already available to that checker: rechecking a
published request and publishing a new identity mapping have different
disclosure consequences. Report the additional information and the roles
that learn it, rather than treating auditability as a single visibility level.

\paragraph{Make the accepted workflow part of the claim.}
The World ID, WebAuthn, and SARA comparison in
Section~\ref{sec:findings:provenance} shows that a supported biometric check
need not be required for every accepted use. Specify the credential form,
biometric requirement, enabled fallbacks, status source, and freshness bound
at the relying party. Check these conditions together whenever multiple
paths reach the same acceptance result. Distinguish gallery deletion,
credential expiry, renewal, and account recovery by the check that enforces
each at use. Across enrolment and issuance, retain the input bindings
formalized in BioBind~\cite{wang2026biobind}; a shared identifier alone does
not establish that private representations encode the same capture.
Evaluate whether the evidence connecting those checks also links users
across services.

\section{Open Problems}\label{sec:open}

The findings leave four design questions open. The separation of query
and maintenance duties motivates checking hidden galleries and their
migrations; the limits of public evidence and accepted workflows motivate
binding private representations and checking fresh status without linking
uses. Each question requires an explicit admission policy, an identified
verifier, and a statement of the information disclosed.

\paragraph{A privately maintained yet checkable gallery.}
How can an outsider check that a hidden gallery contains every accepted
enrolment and no unauthorized entry, while learning neither templates nor a
stable public handle for each person? Verifying a fuzzy 1:N computation over
a committed snapshot addresses one part of this question. A complete answer
also needs evidence about eligibility, recording accepted enrolments,
authorized deletion, and snapshot continuity across concurrent enrolment
sessions: a decision made against $G_t$ must remain valid when it takes
effect. Exact-set transparency
mechanisms~\cite{chase2019seemless} and checked encrypted
evaluation~\cite{xin2026biozkfhe} illuminate different parts of the design
space. Their guarantees cannot simply be concatenated: the meaning of an
entry and the party allowed to change it still need specification.

\paragraph{Migration without an unobserved reset.}
Biometric galleries change representation when a model, threshold, key,
sharing scheme, or storage layout changes. A migration can preserve the
query interface while silently omitting or duplicating entries. What
evidence would allow an external party to check that the new hidden gallery
represents the same enrolled population as the old one? A public count or
root may detect some errors but not establish one-to-one preservation of
people under a changed biometric representation. The migration obligation
should be stated independently of the accuracy and privacy claims of the
new matching algorithm.

\paragraph{Provenance across private representations.}
The input to deduplication, an encrypted gallery record, and an anonymous
credential often use different encodings. What minimal evidence binds them
to one authorized capture without giving relying parties a reusable
cross-service identifier? One approach delegates the binding to protected
hardware; another proves relations among commitments and ciphertexts.
Evaluation should account for both the strength of the source attestation
and what a verifier can observe. A proof of relation among three supplied
objects cannot establish the origin of the first object by itself.

\paragraph{Freshness with unlinkable use.}
Revocation and recovery require an accepted credential to reflect recent
state. Repeated online checks can expose usage, whereas offline proofs may
remain valid against old state. A useful specification must say which party
selects the state root, how old a root a relying party will accept, and how
recovery preserves uniqueness without creating a second identity. These
choices should be evaluated jointly with unlinkability, rather than
reporting revocation support as a yes/no feature.


\section{Discussion and Limitations}\label{sec:discussion}

\paragraph{How to read the comparison.}
A coded value locates a trust dependency under a fixed system, version,
workflow variant, and checking goal; the comparisons in
Section~\ref{sec:findings} explain what each value covers. The codes should
therefore not be read as a security ranking or an aggregate score. An \gO value does not
establish misconduct, and \gU does not establish a vulnerability. Mechanism
controls show what a particular check can establish; they do not inherit the
complete biometric uniqueness claim of the core systems.

\paragraph{Selection and external validity.}
The 23 corpus entries were selected to span system families and mechanism boundaries,
not sampled to estimate prevalence. Some are deployed architectures, others
are reference platforms or paper protocols. A repository that measures a
cryptographic kernel need not implement its paper's complete enrolment
workflow. The paired comparison of six core systems supports a
limited structural analysis, but its counts cannot answer how often a
deployed system omits an enrolment or how many real users are affected.
The conditional entry, the partial infrastructure comparator, the
non-biometric protocols, and the mechanism controls remain visible as separate
groups instead of being forced into the paired comparison.

\paragraph{Documentation and source uncertainty.}
Public specifications can omit private operational checks, and deployed
configurations can change. Our fixed-version analysis therefore identifies
what can be justified by public evidence through the study date. When a
source describes a posted update but not the eligible events that should have
produced it, we record the former as a subguarantee and leave the admission
question with its documented authority. Author review establishes the
coding against these sources; it does not establish the absence of
undocumented operational checks or cover subsequent deployment changes.

\paragraph{Biometric and human assumptions.}
Our analysis does not measure false matches, demographic accuracy, presentation
attack detection, coercion, or the social rule for deciding who is entitled
to enrol. These questions can change the real-world validity of a
one-person-one-entitlement claim. Our narrower purpose is to expose the
technical and organizational guarantor at each interface once a system has
specified its policy. Protected capture can bind bits to a device session
without proving the subject's legal or social eligibility; a perfectly
maintained gallery can still implement an exclusionary policy.

\paragraph{Demonstration scope.}
The synthetic cases of Table~\ref{tab:demo-cases} include intentionally
weakened compositions. Their value is to make a missing implication
reproducible under explicit assumptions. They do not show that
the same conditions hold in World ID, Aadhaar, MOSIP, BioZKFHE, or any other
surveyed system. Establishing such reachability would require a separate,
version-specific audit and is outside this study. In particular, A2 does
not show that any surveyed system can skip an insertion, A4 does not model a
real sensor or trusted execution environment, A6 intentionally removes a policy binding, and A7 has no
Ethereum Virtual Machine implementation of the quorum rule.

\section{Related Systematizations}\label{sec:related}

\paragraph{Trust in self-sovereign identity.}
Krul et~al.~\cite{krul2024sok} systematize trust in self-sovereign identity
along the Trust over IP stack and derive three trust models (trustful,
intermediate, and zero-trust) as nested sets of threats. Their analysis treats
on-boarding as a responsibility of the issuer that is largely outside technical
constraints, and notes that a verifiable credential does not indicate whether
the issuer performed its checks. Our work opens exactly this step for systems
that promise uniqueness: we split it into capture, deduplication, gallery
maintenance, and issuance binding, and record a guarantor and evidence for each.
Their unit of analysis is a whole-system trust model; we identify the guarantor of each obligation within a fixed analysis unit.

Woodruff et~al.~\cite{woodruff2026risk} offer a broad risk-assessment framework
for digital identification systems built from a casebook and expert review.
Our narrower question is what evidence supports a one-person-one-entitlement
claim at each interface of biometric enrolment, gallery maintenance, and
credential use. A system-wide risk review can use our evidence for individual obligations
to locate the responsible actor.

\paragraph{Proof of personhood.}
The Ghost Trilemma~\cite{mukherjee2023ghost} argues that sentience, location,
and uniqueness cannot all be guaranteed in a fully decentralized setting, and
discusses trust anchors at the level of system families. Ford~\cite{ford2020identity}
compares approaches to personhood by inclusion, equality, security, and privacy,
and Siddarth et~al.~\cite{siddarth2020watchmen} review subjective, social
approaches to Sybil resistance. Adler et~al.~\cite{adler2024phc} set out
requirements for personhood credentials and state that a fuller evaluation of
existing personhood systems is beyond their scope. Our comparison uses a different unit: the guarantor of each obligation
within a fixed analysis unit, with query correctness and gallery maintenance
coded separately.

\paragraph{Formal and constructive work.}
Choudhuri et~al.~\cite{choudhuri2026pop} formalize personhood through ideal
functionalities and trusted issuing authorities. We retain this framework (CryptoPoP in
Table~\ref{tab:working-matrix}) as a mechanism control because an abstract attribute-validation obligation does
not specify a biometric capture and 1:N enrolment workflow.
Zaghdoudi et~al.~\cite{zaghdoudi2026sgyid} identify the Ghost Key attack, in
which colluding authorities fabricate a registration, against the earlier GYID
protocol~\cite{lafourcade2019gyid}, and resist it with committee sampling over a
public ledger of plaintext bindings. Their design obtains auditability by
giving up gallery privacy; it enters our comparison as the core system S-GYID
(Section~\ref{sec:findings:population}). Anonymous credential surveys~\cite{bormann2025sokac} systematize
presentation-time privacy and are complementary: they begin after issuance,
where the issuance part of our chain ends at \linkref{L3}.

\paragraph{Biometric and credential binding.}
Proposals that bind biometrics or personhood credentials to Web~3.0
accounts address the association between an account and its
holder~\cite{wang2023account,wang2025zkbid}. Assessing the uniqueness behind
that association also requires examining the \blue{gallery records} used for
deduplication. Our comparison identifies the parties and evidence supporting
\blue{those records} and their maintenance.

BioBind studies the connection between deduplication and authentication.
It distinguishes a correct verdict from the population it covers and provides
composition conditions and a construction~\cite{wang2026biobind}. We use
its analysis where relevant to input binding and state consistency, and
attribute the adapted demonstrations to its artifact. Our contribution is
the common classification and cross-system comparison of documented
guarantees, including authorization evidence, accepted workflows, and
privacy consequences.

Contemporaneous CCS 2026 accepted papers include eBind, whose announced topic
is binding anonymous credentials to humans, and Braid, whose title includes
non-transferable credentials and key recovery~\cite{yang2026ebind,song2026braid}.
We cite their accepted-paper records; because only their titles and announced
topics are available, our corpus does not code them.

\paragraph{Verifiable state outside identity.}
Verifiable key directories~\cite{chase2019seemless} and authenticated
dictionaries make specified updates to an exact-match key--value store
auditable. Malvai et~al.'s SoK~\cite{malvai2026sokad} organizes authenticated
dictionary security definitions and asymptotic lookup/update costs.
Authenticated dictionaries bind query answers to a committed mapping;
SEEMless additionally checks that updates preserve previously committed
entries. Neither property alone establishes who authorized an addition.
Our \linkref{L2} question additionally asks whether a real-world
admission should have been published at all, and what can be checked when the
gallery is a hidden collection of biometric records searched by similarity.

\section{Conclusion}\label{sec:conclusion}

\blue{We systematize the guarantees underlying biometric uniqueness claims by
separating the identity process into six obligations and identifying the guarantor
for each applicable obligation where the evidence permits. Our analysis of 23 systems and mechanisms,
including eight core biometric deduplication systems, reveals differences that
guarantor types alone do not capture. The same guarantor types for query
correctness and gallery maintenance can mask differences in the responsible
parties and their workflows. We also identify limits on what particular checks
establish: preserving a committed history does not prove that new entries were
authorized. In addition, the checks performed when a credential is accepted vary
across workflows; some require fresh biometric verification or confirmation of the
credential's current status, whereas others do not. For six core systems, the
available evidence allows us to identify the guarantor types for both query
correctness and gallery maintenance: three use different types for these
obligations, while three use the same type. These classifications describe how
correctness is established rather than rank systems by security. Based on these
findings, we recommend that systems clearly document the evidence supporting and
connecting the obligations, the trust that remains, and the information disclosed
through verification.}


\section*{Ethical Considerations}
\blue{This work analyzes publicly available documentation, regulations, audit
reports, and open-source code for identity systems. We did not interact with,
probe, or test deployed systems, nor did we collect or process personal data. The
synthetic cases in Table~\ref{tab:demo-cases} use only synthetic data. Cases A1,
A2, and A7 run on a plaintext model, while cases A3--A6 run on local contracts and
an in-process test chain. Our findings are limited to the guarantees supported by
publicly available evidence. The absence of documentation establishing a complete
guarantee does not imply that a particular deployment is exploitable. Because this
research involved neither human participants nor their data, we did not seek
external ethics review.}

\section*{Open Science}
\blue{The research artifact includes the codebook, coding and privacy matrices,
analysis-unit labels, recoding logs, source locators, and demonstration records.
Cases A1 and A2 were developed for this study, whereas A3--A7 were adapted from
the public artifact accompanying related work~\cite{wang2026biobind}, at commit
78c831f1. The archived demonstration run includes hashes of its inputs and
outputs. We verified the archived results against these hashes but did not rerun
the demonstrations. The artifact documentation records a subsequent edit to the A6
script and notes that its two result records contain identical safety-outcome
fields. The original A6 script from 28 October is unavailable. The artifact will be
released publicly with a permanent identifier once the paper is published.}

\section*{AI Use}
Generative AI tools (GPT with Codex, and Claude with Claude Code) assisted with
literature exploration, implementation and debugging, experimental data analysis,
figure layout and writing polish. AI assistants also helped draft the initial
codebook and assisted the source checks behind the coding; the authors adjudicated
every coding decision and verified all 276 coded cells against primary sources
(Section~\ref{sec:method:evidence}). The authors reviewed and take responsibility for
all technical claims, references, security arguments and results.

\bibliographystyle{ACM-Reference-Format}
\bibliography{refs}

\end{document}